%% file: 00-main.tex
\documentclass[sigconf]{acmart}
\AtBeginDocument{%
  }

\setcopyright{acmlicensed}
\copyrightyear{2027}
\acmYear{2027}
\setcopyright{cc}
\setcctype{by-nc-nd}
\acmConference[CHI '27]{Proceedings of the 2027 CHI Conference on Human Factors in Computing Systems}{May 10--14, 2027}{Pittsburgh, PA, USA}
\acmBooktitle{Proceedings of the 2027 CHI Conference on Human Factors in Computing Systems (CHI '27), May 10--14, 2027, Pittsburgh, PA, USA}
\acmDOI{10.1145/3856830.3876760}
\acmISBN{979-8-4007-3071-9/2027/05}

\newcommand{\new}[1]{\textcolor{black}{#1}}
\newcommand{\fix}[1]{\textcolor{black}{#1}}
\newcommand{\rev}[1]{\textcolor{black}{#1}}
\newcommand{\revx}[1]{\textcolor{black}{#1}}

\begin{document}

\title{Pursuing the Substance of Rigor}
\subtitle{On Replicability, Reproducibility, and the Empirical Foundations of Visualization Research}

\author{Arran Zeyu Wang}
\email{zeyuwang@cs.unc.edu}
\affiliation{%
  \institution{University of North Carolina, Chapel Hill}
  \city{Chapel Hill, NC}
  \country{USA}}

\author{Sheng Long}
\email{shenglong@u.northwestern.edu}
\affiliation{%
  \institution{Northwestern University}
  \city{Evanston, Illinois}
  \country{USA}}

\author{Matthew Kay}
\email{mjskay@northwestern.edu}
\affiliation{%
  \institution{Northwestern University}
  \city{Evanston, Illinois}
  \country{USA}}

\author{Danielle Albers Szafir}
\email{danielle.szafir@cs.unc.edu}
\affiliation{%
  \institution{University of North Carolina, Chapel Hill}
  \city{Chapel Hill, NC}
  \country{USA}}

\begin{abstract}
\input{Sections/00-abstract}
\end{abstract}



\begin{teaserfigure}
\centering
\includegraphics[width=0.9\columnwidth]{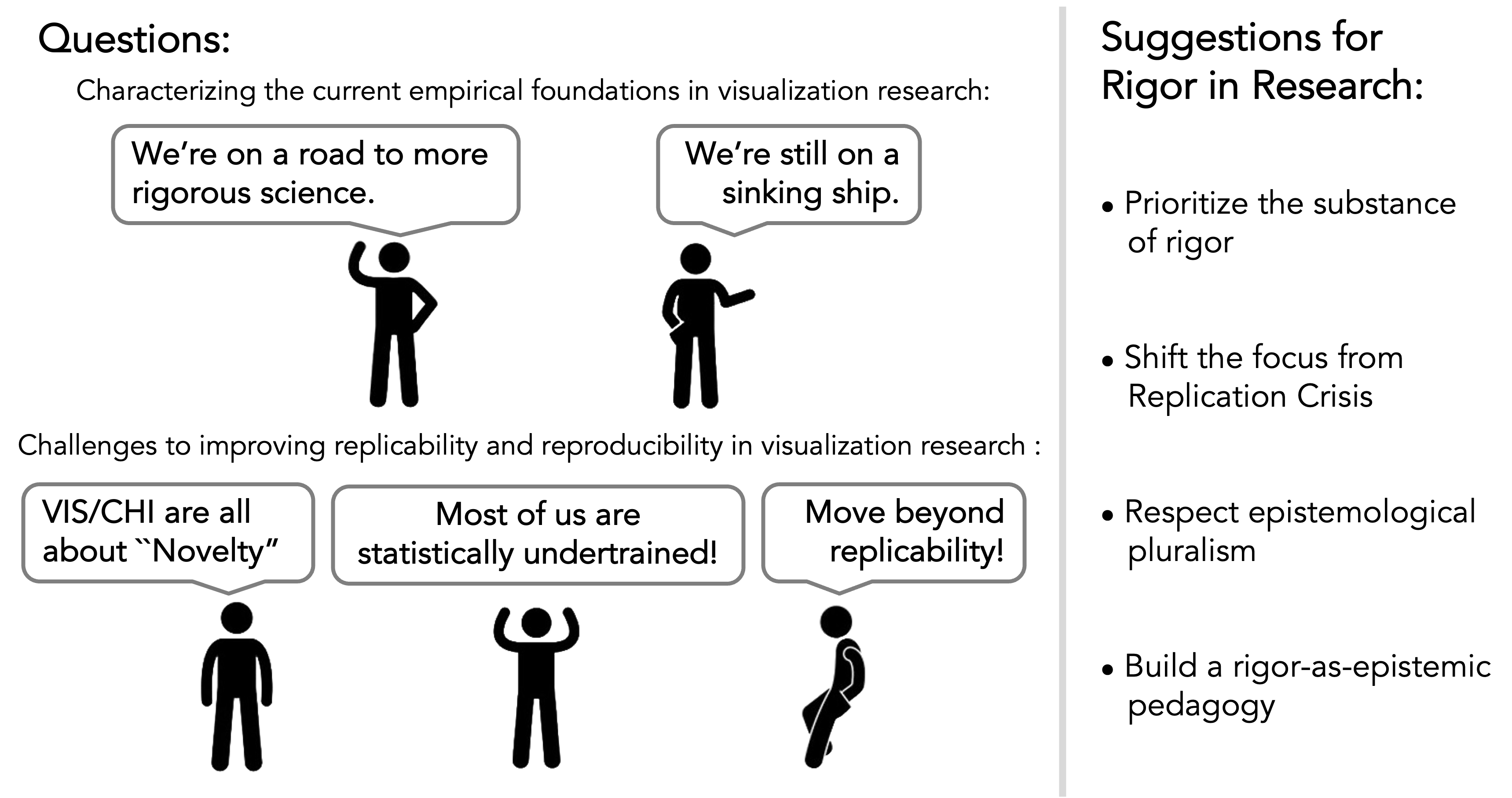}
\caption{An illustration of diverse opinions on two example questions from expert interviews (left) and suggestions for strengthening rigor in visualization (right).
During the interviews, we found different and, at times, opposing opinions, as to the empirical foundations in the field, and identified challenges to improve replicability and reproducibility, such as major venues prioritizing novelty and lacking statistical training.
\rev{It inspires broader discussions about multiple paths for rigorous research which move beyond both replicability and reproducibility.}}
\label{fig:teaser}
\end{teaserfigure}

\maketitle
\section{Introduction}
\label{sec-intro}

\input{Sections/01-sec-intro.tex}

\section{A Historical Perspective}
\label{sec-bg}

\input{Sections/02-sec-background.tex}

\section{Methodology}
\label{sec-method}

\input{Sections/03-sec-method}

\section{Findings}
\label{sec-results}

\input{Sections/04-sec-results.tex}

\section{Discussion: Solidifying the Cornerstones of Visualization Research}
\label{sec-discussion}

\input{Sections/05-sec-discussion.tex}

\section{Conclusion}
\label{sec-conclusion}

\input{Sections/06-sec-conclusion.tex}

\begin{acks}
We gratefully thank the experts for participating in our study and providing valuable insights.
We also extend our gratitude to the reviewers for their insightful comments.
This work was supported by the National Science Foundation under grant NSF IIS-2046725 and NSF IIS-1764089.
\end{acks}

\bibliographystyle{ACM-Reference-Format}
\bibliography{00-main}

\appendix
\section*{Appendix}
\input{Sections/Appendix}

\end{document}

%% file: Sections/00-abstract.tex
Since Kosara's questioning of the soundness of visualization's scientific foundations a decade ago~\cite{kosara2016empire}, researchers have paid increasing attention to reproducibility and replicability. 
Yet we still see few instances of replication within visualization literature and lack consensus on actionable guidelines for employing these ideas to enhance scientific integrity.
This paper presents interviews with 28 experienced visualization researchers, focusing on reproducibility, replicability, and their role in promoting rigorous empirical foundations in visualization research.
Although experts agree on the importance of reproducibility and replicability, their opinions on 
how to make these ideas more actionable deviate significantly: 
the means by which replicability and reproducibility promote \rev{rigorous} research varies, \rev{leading to varied perspectives on the role and importance of them.}
We argue for embracing methods of replicability, such as radical honesty in paper writing, that prioritize the substance of rigor, like building logical chains of inference for conclusions, instead of the performance of rigor, like or replicating for replication's sake.
We call for acknowledgments of epistemological pluralism when defining best practices in replication and related open practices, making varied needs of \rev{rigor} an epistemic practice in research training and execution.

%% file: Sections/01-sec-intro.tex
Scientific knowledge is developed through a cycle of theorization and validation.
People generate hypotheses about a particular phenomenon, then use a series of methods to prove or disprove their hypotheses.
As the cycle repeats, we steadily accrue more evidence of accurate hypotheses and refine incorrect assertions.
The ideas of replicability---the ability to repeat an investigation with a similar approach to generate similar results---and reproducibility---the ability to conduct the same analyses to generate the same conclusions---are core to this process~\cite{national2019reproducibility}.
Replication increases our confidence that a particular set of evidence and the conclusions that stem from it are valid.
However, many recent investigations have failed to replicate findings from a significant number of studies across many fields. For example, 64\% of classical psychology experiments were not successfully replicated in a large-scale study~\cite{open2015estimating}.
Such concerns about reproducibility and replicability led to the so-called \emph{replication crisis}, and
later spread across the whole scientific community~\cite{baker2016reproducibility, national2019reproducibility, cockburn2020threats}.
These concerns stem from the potential lack of emphasis on and standardization of empirical validation and methodological \textit{rigor} of research.
Without a solid research foundation, this crisis means we may risk perpetuating unverified claims and potentially misleading findings, resulting in unexpected real-world risks~\cite{besanccon2021open}.

Within 
visualization research, 
Kosara~\cite{kosara2016empire} highlighted the potential lack of replicability and its subsequent implications for scientific rigor, famously asking if visualization research was becoming ``\emph{An empire built on sand.}''
This provocative question highlighted the lack of 
critical examination of established research and resulting assumptions about what makes a ``good'' visualization, citing a tendency to keep publishing novel tools and techniques without thoroughly validating the previous research underlying these approaches.
Subsequent work by Kosara~\cite{kosara2016empire, kosara2018skipping} and others~\cite {correllAreWeMaking2022, correll2020we, fekete2020exploring, isenberg2024state, besanccon2019continued, besanccon2020open, liang2026beyond, lin2024striking} demonstrated the pressing need for visualization to critically assess and validate its contributions to ensure that novel innovations are built on reliable foundations.
The lack of those aspects may cast doubt on the reliability of 
visualization research 
and hamper our ability to effectively build upon prior work.

Recent years have seen a shift towards efforts focusing on building replicable and reproducible research environments, including panels and tutorials~\cite{fekete2020exploring, wacharamanotham2022transparent}, research platforms\cite{cutler2026revisit, ding2023revisit}, pedagogy~\cite{syeda2024vis}, publication venues~\cite{elliott2020design, besanccon2023journal}, and design spaces~\cite{liang2026beyond, liang2026replication}.
Contemporary reflections on empirical visualization~\cite{isenberg2024state, besanccon2024merits, lin2024striking, correllAreWeMaking2022, kosara2018skipping} 
suggest that replication and reproducibility are two of a diverse set of ways to strengthen the field's \emph{empirical foundations},\footnote{\fix{Empirical foundation refers to the grounding of guidelines, frameworks, and system evaluations in evidence derived from systematic observation, measurement, and experimentation.}} but we lack a clear consensus on which of these ways offer the best course of action. 
\rev{Part of this lack of action may stem from the epistemic pluralism of the field \cite{saharan2026critical}: while some visualization research resembles the positivist quantitative empiricism classically associated with replication, the connection between past guidance and other methods, such as qualitative research or design-oriented efforts like design studies \cite{sedlmair2012design}, is less clear.  Further, despite these efforts, we continue to see very few replication studies published, raising questions about what friction researchers encounter that prevents us from acting on these calls to action. }

\fix{In this work, we captured experts'
perspectives on replication, reproducibility, and the empirical foundations} 
of visualization research through interviews with 28 visualization experts (\rev{including one with only written responses}).
Our results show clear alignment in general perceptions of the importance of replication and reproducibility:
They simultaneously noted the necessity of reproducibility and replicability alongside the lack of replication publications in the field,
attributing this underrepresentation to a range of factors including reviewing and publication norms prioritizing novelty, lack of statistical and empirical training, 
perceptions of replication as not reflecting a ``serious'' research contribution, and fear of replication failure and its subsequent implications. However, 
opinions diverged as to the overall state of the empirical foundations of the field and the role replication and reproducibility have in those foundations. Some experts held optimistic opinions suggesting we are on a road to an empirically well-grounded visualization science given the growth of replicability efforts and increased quality of methods.
Yet, others were more cautious 
for diverse reasons and tensions.

\rev{Critically, a core tension emerged between these groups centered on the idea of replication and reproducibility as core signals of \textit{rigor}, 
the quality of the inferential connection between a research question, evidence, analytic or design processes, and claims made by using scientific method to ensure robust and unbiased experimental design~\cite{national2019reproducibility, national2018enhancing}.}
\rev{
Guidance for replication in current visualization research often reflects positivist and post-positivist traditions that are prominent in quantitative empirical research~\cite{park2020positivism}, including experiments, benchmarks, and statistical inference.
Our interview responses largely implicitly assumed this perspective. 
However, the pluralistic nature of visualization raises questions as to whether these approaches lead to replicability as a universal hallmark of rigor. 
In other perspectives like qualitative methods and design studies~\cite{meyer2019criteria, JOHNSON20207120}, rigor may instead involve factors and criteria such as credibility, reflexivity, positionality, transparent processes, and transferability to related contexts.
These forms of rigor address different questions than direct replication, while still making the path from situated evidence to a contribution reliable.}
\rev{Rigor is a broader construct that affects both reproducibility and replicability~\cite{national2019reproducibility}. 
Participants noted that neither is sufficient for truly characterizing rigor: a study can be reproducible and replicable yet poorly designed, or rigorous yet difficult to reproduce or replicate because its data are restricted or the same study is impossible to reconduct~\cite{national2019reproducibility}.}

\revx{The results further triggered discussions on a more emergent and related concept}: we revisit the meaning of ``\emph{rigor}'' for visualization research and how it shapes the need for and form of replicable and reproducible visualization research.
We argue that enhancing rigor requires more than simply conducting more replication studies. Instead, visualization needs a pluralistic, contribution-sensitive, and pedagogical account of rigor. Rigorous research treats replication and reproducibility as practices for strengthening inference and cumulative knowledge, but not necessarily as universal litmus tests, badges, or rituals.
These implications can help strengthen the cornerstones of the empirical foundations of the field to actionably frame rigor in visualization research.
We call for acknowledgments of \rev{epistemological pluralism when defining best practices in replication and related open practices, making varied needs of \rev{rigor} a pedagogical practice}.
We hope the paper can move the conversation from a focus on the \textit{performance} of rigor to the \textit{substance} of rigor.

\vspace{0.2em}

\noindent \textbf{Terminology}:
\label{sec-offical}
Since varied understandings of replicability, reproducibility, and rigor exist, we leverage the definitions utilized by National Academies~\cite{national2019reproducibility} and National Institutes of Health~\cite{national2018enhancing} for clarity:

\noindent \textbf{Reproducibility} focuses on computational accuracy and transparency. If an independent team uses the original data, analytical code, and protocols to achieve the same results, the study is reproducible.

\noindent \textbf{Replicability} focuses on scientific validity and generalizability. It means that conducting a new study with different subjects/data, but following the same procedures as the original, yields consistent findings.

\noindent \textbf{Replication Study} refers to an independent study that seeks to verify the results of a previous study. It can be a \textit{direct replication} (imitating the original methods exactly or as much as possible) or \textit{a conceptual replication} (testing a similar core hypothesis with different methods)~\cite{derksen2022kinds}. 

\noindent \rev{\textbf{Scientific rigor} is the strict application of the scientific method to ensure unbiased and well-controlled experimental design, methodology, analysis, interpretation, and reporting of results~\cite{national2018enhancing}.}

%% file: Sections/02-sec-background.tex
\begin{figure*}[htbp]
    \centering
    \includegraphics[width=0.95\linewidth]{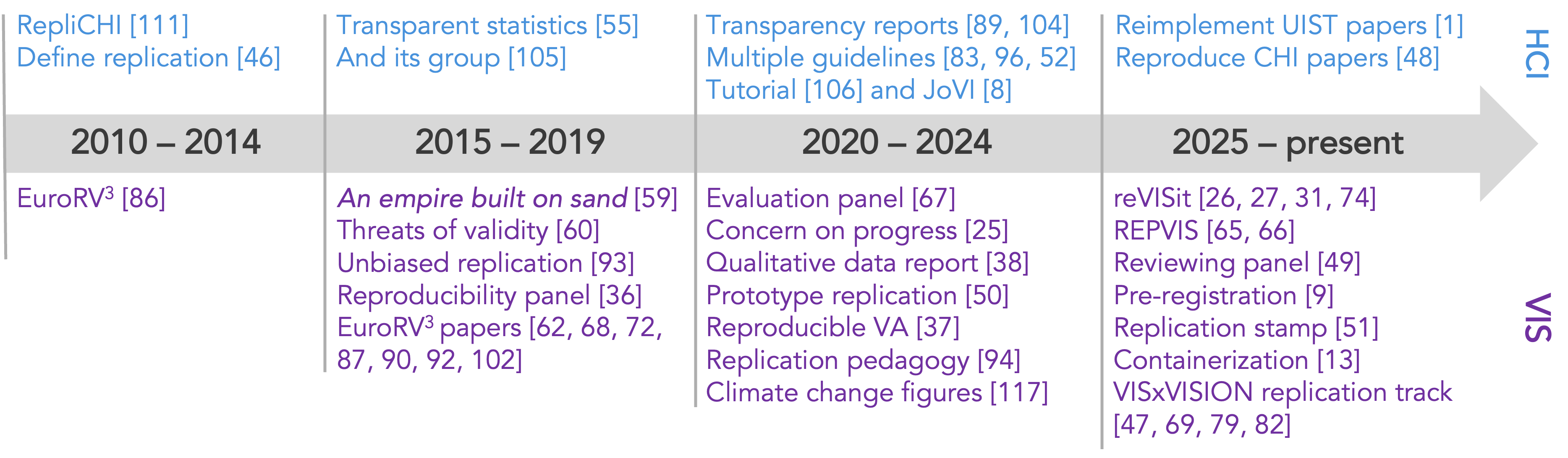}
    \vspace{-0.5em}
    \caption{A timeline of past efforts relevant to reproducibility, replicability, and empirical foundations within the visualization (below) and broader HCI community.}
    \label{fig:timeline}
\end{figure*}

Past efforts on reproducibility and replicability have 
appeared across venues in visualization and HCI. 
We provide an overview with a timeline (see \autoref{fig:timeline}) of these topics.

RepliCHI~\cite{wilson2011replichi}
was initiated in 2010
and has encouraged early discussions intended to develop the foundations of replicability and reproducibility in HCI, including 
defining replication studies and the need for deeply analyzing replications in HCI~\cite{hornbaek2014once}.
Later, Kay et al.~\cite{kay2017moving} 
emphasized the importance of transparent statistics in HCI research to allow other researchers to independently and rigorously replicate results, verify findings, and detect errors. 
The resulting transparent statistics group~\cite{wacharamanotham2018special} 
provided statistical guidelines for transparent research and held regular events at both ACM CHI and IEEE VIS.
Despite these efforts, sharing \fix{detailed materials like results, analysis, and data} remained uncommon within the broader HCI community as of 2020~\cite{wacharamanotham2020transparency}, and randomly-sampled papers at CHI 2022 performed better on only 18 out of 45 criteria associated with replicable data practices, such as reported IRB information and participants' consent, than randomly-sampled papers at CHI 2017~\cite{salehzadeh2023changes}.
Therefore, a series of guidelines was proposed, including open practices for crowdsourcing experiments~\cite{ramirez2021state}, qualitative research~\cite{talkad2020transparency}
, and different HCI research contributions~\cite{jansenManyWaysBeing2024}, with a research transparency tutorial taught several times at IEEE VIS and ACM CHI~\cite{wacharamanotham2022transparent}.
A journal for visualization and HCI research, JoVI, promoting open science was then established~\cite {besanccon2023journal}.
In 2026, a report successfully reproduced 37 results from 76 CHI papers~\cite{Iarygina2026on} while another report presents encouraging results using AI to reimplement UIST systems, providing pathways to improve reproducibility for technical HCI community~\cite{Adar2026revibing}.

Within visualization, in EuroRV$^3$~\cite{turton2017eurovis} workshop initiated with reproducibility as one of main perspectives, researchers discussed reproducibility topics in scientific visualization~\cite{vad2015reproducibility, lawonn2015reproducibility, scharnowski2015reproducibility}, medical visualization~\cite{linsen2016uncertainty, rosenthal2016ophthalvis}, and visual analytics~\cite{muller2015reproducibility, smuc2015should}.
VIS 2019 hosted a reproducibility panel that led to recommendations for reproducible research~\cite{fekete2020exploring}, such as providing clear, specific, and complete information reporting formats for methods and products.

Much of the discussion around reproducibility and replicability in visualization has appeared in the BELIV Symposium. 
At BELIV 2016, Kosara~\cite{kosara2016empire} initiated his provocation that visualization research lacks sufficient empirical foundations, issuing a call to conduct replication studies and question the underlying hypotheses from even the most foundational visualization knowledge.
Stemming from this provocation, Kosara proposed six threats and opportunities to avoid a replication crisis in visualization research~\cite{kosara2018skipping}: statistical flukes, questionable research practices, analysis problems, study design flaws, overgeneralized conclusions, and misinterpreted results.
Methodologically, Sukumar and Metoyer~\cite{sukumar2018towards} discussed perspectives on how to design unbiased replications for visualization research.
Correll~\cite{correllAreWeMaking2022} introduced three methodological challenges that hinder progress in visualization contributions: rigor of the methods, applicability to practice, and theoretical structures of 
chart interpretation.
Recent efforts considered actionable structures to encourage replication, including methods to improve qualitative analysis transparency by emphasizing the importance of contradictory quotes~\cite{friedl2024proposing}, critically acknowledging that pre-registration is a plan that can be changed and not a prison of conducted research~\cite{besanccon2024merits}, calling on the community to better recognize papers making substantial efforts for graphical replication stamps~\cite{isenberg2024state}, and suggestions using containerized system development methods to improve reproducibility~\cite{breimer2026facilitating}.

Replication and reproducibility have also become topics of interest shaping the publication process within visualization research. 
In panels on evaluation and reviewing at IEEE VIS 2024-2025, people discussed how the increasing complexity of evaluation and reviews emphasizing novelty may hinder the quality and reproducibility of research contributions~\cite{lin2024striking, isenberg2025panel}.
Discussions around reproducibility have permeated workshops across a range of disciplinary topics, such as prototype replicability for industry~\cite{isenberg2022personal}, replication pedagogy~\cite{syeda2024vis}, reproducible visual analytics~\cite{franke2023toward}, and replicability of climate visualizations~\cite{ying2024exploring}.
The 2026 VISxVISION workshop~\cite{elliott2020design} published replication studies of prior VIS/CHI research, including color discrimination~\cite{hye2026ten}, mean judgments in line graphs~\cite{sheng2026are}, fMRI visualization~\cite{orang2026can}, and just-noticeable differences in layered visualizations~\cite{ponti2026evaluating}.
These efforts show that these ideas have penetrated a variety of sub-communities in visualization research, and they have led to contributions in techniques and methods.
For example, REPVIS~\cite{liang2026beyond, liang2026replication} introduced a design space for replication-related studies,
ReVISit~\cite{ding2023revisit, nobre2021revisit} supported creating reproducible and shareable online websites for empirical studies, allowing think-aloud~\cite{cutler2025crowdsourced} and full experimental cycle control~\cite{cutler2026revisit}.

Taken together, this timeline shows a rapidly-growing progression through different layers of the problem.
The HCI community first established replication and statistical transparency as legitimate methodological concerns for visualization and related research.
The visualization community then adapted those concerns to its own discussions about contribution types, data constraints, and evaluation norms.
Continuous efforts like BELIV converted them into a body of methodological guidance about validity threats and study design.
The most recent wave of efforts has begun to build infrastructure and incentives grounded in this guidance.
However, there remains a persistent gap in integration: these efforts and artifacts remain distributed across venues, subcommunities, and contribution types without clear means for unification or rectification.
It remains unclear how these fragments should be prioritized, combined, and adapted across subcommunities, as no single effort yet resolves how rigor should be judged across visualization's epistemological diversity.

%% file: Sections/03-sec-method.tex
We derived interview questions from a preliminary non-exhaustive review of materials related to replication in visualization research, such as replication papers~\cite{dragicevic2017blinded} and open-practice chairs' reports in past VIS~\cite{VIS24Open}.
Please see \autoref{appd-lit-review} for the review and materials.
This study has been approved by UNC Institutional Review Boards.

\subsection{Interview Design and Procedure}
\label{sec-interview}

\begin{figure}[t]
    \centering
    \includegraphics[width=0.8\linewidth]{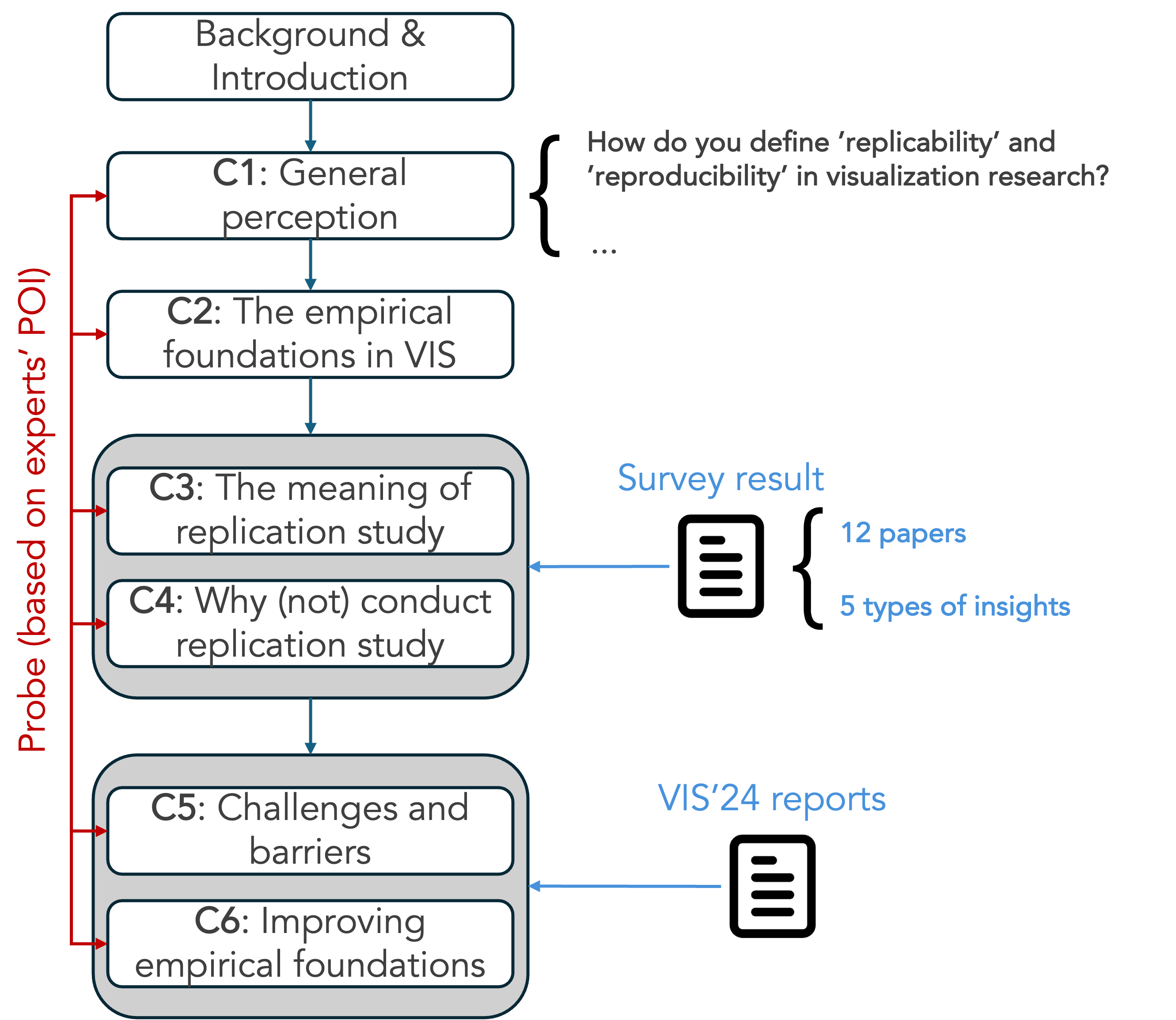}
    \caption{An overview of our expert interview procedures.}
    \vspace{-1.5em}
    \label{fig:interview}
\end{figure}

We conducted semi-structured interviews using a prepared protocol.
Please see \autoref{fig:interview} for an overview of the interview design.
Participants were encouraged to think aloud through their responses, allowing us to deeply explore points they wished to elaborate on.
Our questions centered on six core concerns about replicability and reproducibility in visualization research, e.g., \textbf{C1}: \emph{What is your current perception of the meaning of replicability and reproducibility?} 
See \autoref{appd-concerns} for all concerns.
For each of the concerns, we designed a set of questions probing different perspectives.
See the \textcolor{blue}{\href{https://osf.io/2s9dg/overview?view_only=cfa3c1050e504161aa9e252709a32aba}{OSF Supplements}\footnote{\url{https://osf.io/2s9dg/overview?view_only=cfa3c1050e504161aa9e252709a32aba}}} for the interview script.

Interviews ranged from 30 to 60 minutes. 
Participants were first introduced to the background and goals, then provided informed consent.
Then, we asked them questions based on ordered concerns (C1--C6).
We reordered concerns where the flow of the conversation warranted adjustment.
The interview was closed by an opportunity to share additional thoughts.

\subsection{Participants Recruitment}
We first identified a list of experts from diverse backgrounds who have been involved in relevant discussions, served in active roles, or led reforms around reproducibility and replicability in IEEE VIS, ACM CHI, and related venues.
To avoid selection bias and cover different perspectives and epistemological orientations from visualization researchers and practitioners, we extended our sampling to consider primary expertise to recruit more experts from research areas (as defined under the current IEEE VIS area model) underrepresented in these roles.

We recruited experts via direct email, providing the study's introduction and consent.
We interviewed 28 experts, including one who provided written-only feedback.
The online interviews happened from January to July 2025.
We randomize the experts' order and use the pronoun \emph{they} to preserve anonymity.
\rev{We use ``$Pi$'' for a participant's opinion and ``[$Pi$]'' for a participant's quote}.

All participants are or have been involved in visualization and HCI research and have published papers at major visualization and HCI venues.
The participants' experiences spanned a range of career roles and stages: 5 were senior Ph.D. students or postdoctoral researchers, 23 have or have had professional academic roles (professors of various ranks, research scientists, PIs, or equivalent), and 10 have or have had professional industry roles (researchers, scientists, engineers, or equivalent).

Participants' combined expertise spanned almost all areas of visualization and a wide range of related HCI topics,
including accessibility, applications, cognition and perception, design studies, empirical research, health informatics, human factors, immersive analytics, scientific visualization, user interfaces and systems, interaction techniques, machine learning, psychology, qualitative and quantitative analysis, research methods and statistical transparency, sports analytics, and mixed reality.
In total, our participants consisted of 7 females and 21 males, with professional experience ranging from 5 years to more than 30 years (Mean: 16.5, SD: 9.4) 
working in a range of countries (North America: 19, Europe: 11, Asia/Oceania: 6).
Collectively, participants have published more than 250 papers at ACM CHI/UIST (Mean: 9.6, SD: 7) and more than 450 papers at IEEE VIS/TVCG (Mean: 17.1, SD: 11.7).
All other non-aggregated statistics are kept confidential to preserve anonymity.

\subsection{\rev{Diffractive Analysis}}

\rev{We initially planned to conduct a thematic analysis.}
However, during discussion and reflection on the interview results, we found that experts' perspectives were rich, diverse, complex, sometimes unique, and sometimes directly in opposition, which made it challenging to consolidate responses into consensus themes reflecting the full set of perspectives.
Therefore, we decided to conduct a more exploratory approach.
\rev{Similar to prior work in visualization and HCI research~\cite{Lazar2021Adopting, Akbaba2023Troubling, Burns2025Intra, Robson2024Thinking}, 
we employed a diffractive analysis approach~\cite{Murris2019Diffracting, barad2018diffracting} to examine experts' reflections and opinions and capture more of the nuance and complexity of participant experiences \cite{Akbaba2023Troubling}.}
This approach employs active and situated judgments that preserve the full range of viewpoints, treating minority perspectives with equal importance---an opinion mentioned by fewer experts does not mean it is less meaningful, especially given the experts' diverse methodological and epistemological orientations~\cite{friedl2024proposing}.

\rev{The transcript analysis was conducted by two of the authors, and the final analysis results were completed through rounds of discussion by all authors.
The two authors initially discussed each interview immediately after to capture preliminary impressions. 
After all interviews, one of the two authors above re-aligned transcribed utterances to the interview questions, which were reviewed by the other.
Then the two authors met weekly, discussed and re-read the transcripts, and generated a summary of important opinions for each expert on each question.
Afterwards, all authors met together regularly to discuss the summaries to derive insights and themes.
During this process, all authors agreed to introduce the results by reporting opinions that appeared in the interviews from all experts instead of summarizing limited themes.}

\rev{All authors together discussed the findings and organized them into five aspects (from \autoref{sec-4.1} to \autoref{sec-4.5}).
The discussions brought each author's unique perspective to gain high-level insights and reflections: two senior authors have conducted visualization research spanning a range of contribution types \cite{lee2019broadening} including quantitative and qualitative experience and statistical expertise; one senior and one junior author have conducted/published research related to replication and reproduction; and two junior authors have led both quantitative and qualitative research projects.
Two authors drafted narrative for analyses results and were read and revised in detail by two senior authors, resulting in one redraft to better structure the results and communicate experts' opinions and tensions.
Two authors drafted the initial reflections and discussions, which were iteratively read and revised by two senior authors.}

%% file: Sections/04-sec-results.tex
Experts broadly agreed on high-level perspectives on replicability and reproducibility (e.g., that ``\emph{replication matters}''), but their views diverged considerably when discussion moved to specific details around the causes and actionable steps associated with these broader concepts, such as \rev{what constitutes sufficient empirical foundations, actionable guidelines (if any) for the field, and matters about research rigor}.

\subsection{The State of Empirical Foundations}
\label{sec-4.1}

Discussions about the state of the broader empirical foundations in visualization are deeply intertwined with perspectives on replication and reproducibility: replication and reproducibility are often seen as a significant element of rigorous and strong empirical knowledge. To lend context to recommendations about replication and reproducibility, we first characterized perspectives on the empirical foundations of the field and the role of reproducibility and replicability within these foundations.

\subsubsection{Defining Reproducibility and Replicability in Visualization}

Interviewees generally agree on the importance of reproducibility and replicability, and some experts viewed them as natural, almost implicit expectations for visualization research: ``\emph{If you published some work, people should be able to verify if you’re right in some ways.}'' [$P23$].
Experts broadly agreed on their respective definitions 
but treat them as having different functional properties.
We synthesize experts'
definitions of these terms in visualization to provide a domain-specific complementarity for the
definitions in \autoref{sec-offical}:

\vspace{3pt}\noindent\textbf{Reproducibility} in visualization refers to the ability to obtain the same visualization figure, VA system function, data analysis result, or quantitative metric using the original code and data.

\vspace{3pt}\noindent\textbf{Replicability} is 
the ability to validate the original hypotheses, insights, or observed user behavior through a new study on the same visualization and experimental setup, usually conducted by different researchers.

Reproducibility was seen as more procedural: it relies on how well a paper's authors provide original code and data
and related documentation.
Replicability was seen as grounded in the scientific execution, depending more on the rigor 
of the study design 
and whether its core contribution is generalizable.

Replicability and reproducibility are considered core aspects related to the empirical foundations of a field~\cite{kosara2016empire, kosara2018skipping}, as they can reduce threats to validity and resolve concerns such as by strengthening the proof of hypotheses and providing empirical evidence on aesthetic judgments.
\new{Yet agreement on these terms does not imply agreement on the state of empirical foundations in the field they are meant to support.
Experts largely shared a vocabulary of rigor, but they did not share a diagnosis of how rigorous visualization research currently is.}
Some were optimistic about the progress of rigorous empirical grounding seen in recent research, while others noted that growing empirical work does not necessarily imply strong grounding.
\new{This distinction separates what the community values in principle from how it judges the community's present empirical condition by experts.}

\subsubsection{Optimistic Perspectives on the Foundations of Visualization}

A slim majority of experts (15) held a positive or slightly positive view of the empirical foundations of the field.
They mentioned that the empirical foundations today are much better than they were ten years ago.
The recent growth of empirical studies and related initiatives signals that the field is progressively moving towards more rigorous evaluation practices which both empirically confirm (and therefore strengthen) foundational knowledge and 
build sound new knowledge about visualization.
This optimism was largely tied to growing value placed on empirical methods and the broad influence of psychological researchers in visualization.

\vspace{0.1em}

\noindent \textbf{More rigor, more empirical, and closer to science.}
The most common reasons 
for positive sentiment towards empirical foundations in visualization were the increasing awareness and adoption of more rigorous research methodology
and the rise of user-centered evaluation methods within the field.
Experts 
noted a growing community-wide recognition of the importance of empirical evidence for supporting the effectiveness and usability of visualization techniques.
This progress was usually discussed in terms of ``\emph{more and more empirical research [being] a sign for our field to be more in real science}'' [$P23$] or that visualization has started to ``\emph{promote the Science with the capital S}'' [$P20$].

\vspace{0.1em}

\noindent \textbf{Benefits from the field's strong interdisciplinary influence.}
Experts mentioned that visualization's interdisciplinary tradition---especially its alignment with cognitive science and psychology---may help contribute to the foundations of the field and offer more rigorous pathways for encouraging replication and reproducibility.
$P9$ highlighted this aspect by comparing it to the broader HCI research community:
\begin{quotation}
``\emph{Visualization research appears to be more actively engaged with replicability and reproducibility..., such as those discussions surrounding visualization methodologies at BELIV, ... [Compared to HCI,] researchers from fields like psychology and cognitive science have a greater involvement in those discussions at VIS.}'' [$P9$]
\end{quotation}
While psychology holds a strong presence within both HCI and visualization, participant sentiments suggested that the structure of opportunities at visualization venues have given psychology researchers an opportunity to more broadly shape the field. 
$P7$, who is a long-standing 
leader in transparent and replicable research in the broader HCI community, shared 
that the audience of such early targeted efforts in HCI like the transparent statistics meet-ups was usually the same small cohort of researchers every year. 
By contrast, they
also observed that BELIV has been able to attract considerably wider attention within visualization research, \fix{which has broadly inspired discussions of replicability across the visualization community by exposing a broader range of researchers to the core ideas behind replication~\cite{kosara2018skipping}}.

\subsubsection{Pessimistic Perspectives on the Empirical Foundations of Visualization}
Many of the remaining researchers expressed more cautious or even pessimistic views on the empirical foundations of visualization. 
Even among those who acknowledged the progress the field has made with respect to replication and reproducibility, enthusiasm was tempered. 
In part, this temperance reflected sentiments that replication in visualization research is far from a solved problem. As $P8$ put it, ``\emph{we're slowly getting better but still not good enough}''.
Other experts were more pointed in their criticism, positing we may be on a ``\emph{sinking ship}'' [$P21$], \fix{which hints the field may be in a 
precarious position where it lacks significant empirical foundations, but people are not aware of this absence}. Key reasons for pessimism include differences in visibility, lack of training in empirical methods, and limited theories to structure effective replication.

\vspace{0.1em}

\noindent \textbf{We are only familiar with the best work.}
Several experts stressed that people's optimism may reflect a selection bias: 
\begin{quotation}
\label{quote-1}
``\emph{The best visualization research demonstrates high quality, rigor, and reproducibility ... Some low quality accepted papers may be influenced by factors like framing effects and education levels, some may just look like massive collections and totally unreplicable... what we considered to be `good quality' remains unclear.} '' [$P5$]
\end{quotation}
This observation hints at a tendency to only focus on the best and most widely recognized work and most visible efforts, while overlooking the quality of many accepted papers and lack of replication more broadly. The high visibility of good science may artificially inflate our perception of its prevalence.

\noindent \textbf{Most visualization researchers are undertrained, statistically and empirically.}
While several strong examples of reproducible research were mentioned, experts expressed 
concerns
that a good portion of visualization researchers may lack formal training in statistical and empirical methods. As most visualization researchers come from a computer science background, concepts like experimental design are often learned on the fly rather than as part of their core formal training. This lack of training can result in poor execution or %
oversights in the review process that establish a flawed standard, creating skepticism regarding existing empirical research. 
\begin{quote}
``\emph{(The empirical foundation) is very bad...I am very skeptical of a lot of the current work in the data visualization community, including my own.}'' [$P21$], 

``\emph{There were a lot of papers claiming empirical things without having proper evidence.}'' [$P14$].
\end{quote}
Such concerns often cited the lack of standardized pedagogy on empirical methods, a prevailing emphasis on building new tools over validation, and a low focus on statistical education.
Experts worried that people ``\emph{learn from mimicking existing papers}'' [$P8$] instead of from a well-designed, structured %
pedagogy and subsequent curriculum.
If these ``\emph{mimicked}'' [$P2$] papers have 
methodological and statistical flaws, those flaws are replicated in the next generation of research, leading to a potential decline in scientific quality~\cite{devezer2024there}:
\begin{quotation}
``\emph{Particularly the majority from a CS background without training (in stats)...(in some of the work) The whole analysis focuses on significance and p-value compared to 0.05. But this is absurd, for science that doesn't mean anything and can be arbitrary. We should reason in terms of evidence and the strength of evidence instead.}'' [$P16$]
\end{quotation}

\noindent \textbf{We still lack theories to guide studies.}
Beyond methodological training, researchers expressed a need for the community to think more about \textit{why we conduct a study}~\cite{buzbas2023logical}.
Experts cited 
how having theoretically grounded hypotheses to inspire a study can ultimately strengthen its validity.
\begin{quote}
    ``\emph{Methodological rigor would help. But if we don't have theories, are we running a study because we've been told to run a study? Or are we running a study because we have a theory or hypotheses that we really care about and want to collect evidence for or against? A lot of the empirical work is like not even wrong.}'' [$P21$]
\end{quote}
\fix{This argument echoes recent concerns about the growing pressure to conduct larger numbers of evaluation studies \cite{lin2024striking} and 
hints at the need for grounded theories to guide visualization research and design. Without such theories, participants felt that we cannot reliably judge whether a research study should be conducted or not, let alone the soundness of its design for addressing target research questions}.
However,
developing standardized theoretical foundations is difficult for visualization
as it sits at the intersection of ``\emph{HCI, psychology, arts, physics, machine learning, and so on}'' making ``\emph{our foundations are really scattered.}'' [$P11$]
\fix{This interdisciplinarity, while seen as a reason for optimism by many participants, also suggests our empirical foundations must draw on multiple traditions, 
making the problem of grounding visualization research even harder.}

\subsubsection{Where do we need more rigorous empirical foundations?}

We probed experts' opinions on which sub-areas of visualization research would benefit most from more rigorous foundations enabled by enhanced reproducibility and replicability.
The short answer is ``\emph{all areas in the data visualization community}'' [$P3$]
We did, however, observe a few specific areas 
commonly raised across interviews: 

\vspace{0.1em}

\noindent \textbf{Empirical Research}.
Studies involving human subjects, mostly with quantitative evaluations (e.g., user studies measuring task performance or perception of visualizations) provide obvious opportunities for strengthening our empirical knowledge. Participants broadly emphasized the importance of open practices for promoting replicability in these contributions, such as prioritizing the release of data and analysis scripts to enable the reproducibility of the reported results and ``\emph{following the movement of open science and making your code and your experimental stimuli available online}'' [$P8$] \fix{as commonly stated by open-practice reports~\cite{VIS24Open}}.

\vspace{0.1em}

\noindent \textbf{System/Technique}.
Systems and technique contributions often draw on foundational research to justify their designs and empirical arguments for evaluating their contributions. Research introducing new visual analytics systems or visualization techniques could foster replicability by releasing source code where possible to allow for independent verification and replication of the implementation and its functionality.
Notably, replicable practices mean that the code should be able to run without the need of extensive edits and configuration: ``\emph{being available isn't equivalent to being accessible}'' [$P6$].

\vspace{0.1em}

\noindent \textbf{Data/Benchmark}.
One challenge for replication and reproducibility is a lack of benchmarks (e.g., tasks or datasets) that can help bridge research efforts addressing common goals. Experts noted that visualization 
could benefit from 
using common datasets and tasks for evaluating visualization techniques to promote a ``\emph{benchmark-driven culture for fair evaluation across systems}'' [$P1$] and prioritize the release of not only the dataset itself, but also the benchmark tasks, baseline models (if applicable), and the experimental settings used for evaluation to facilitate comparison and replication across different studies. Such efforts would provide common ground to connect results across studies, enabling novel contributions to partially replicate prior findings and extend these findings to new contributions through their own evaluative efforts.

\subsubsection{\rev{Diverging Opinions about Rigor}}

\rev{\textbf{Rigor} was discussed very differently among experts.
Experts generally agreed rigor was not synonymous with either replicability or reproducibility, but their specific opinions diverged as to how these concepts interrelate.
The majority of opinions, most of which were from experts with extensive empirical and system/application research experience, reflected the necessity of promoting replicability or reproducibility to increase rigor; for example, rigor was discussed as emerging from ``\emph{controlled experiments}'' [$P1, P2, P7, P8, P11, P28$], ``\emph{statistical reasoning}'' [$P3, P16, P21, P23, P27, P28$], ``\emph{benchmarks}'' [$P1, P26$], and the ability to verify a reported effect in terms of ``\emph{significance}'' [$P18, P26$] and ``\emph{effect sizes}'' [$P2, P8, P14, P27$].
However, it is necessary to note that such quantitative verification is not the only legitimate form of rigor, but rather tightly reflects the positivist orientation traditionally associated with conversations of replication and reproducibility.
Other experts, who have more experience in design study, qualitative methods, and accessibility research, tended to more losely couple replication and rigor, instead emphasizing that meaning and forms of rigor depending on different research ``\emph{types/contexts}'' [$P25$], such as transparency across ``\emph{study stages}'' [$P16$], ``\emph{reflexivity}'' [$P4$] from researcher, meaningful ``\emph{counter-examples}'' [$P10$], ``\emph{transferability}'' [$P17$] to broader contexts, and ``\emph{disclosure}'' [$P2$] of ``\emph{prompt design and interaction logs}'' [$P24$] on generative AI.
Please see more examples of such cases in \autoref{sec-4.4}.
Careful attention to these factors can make research contributions rigorous without requiring conventional positivist notions of replicability and reproducibility---which can be hard to achieve, counterproductive, or theoretically impossible in non-quantitative areas given the rich and situated nature of individual participant experience and the interpretivist integration of researcher perspective in many design-based methods.}

\subsection{Why Don't We Conduct More Replication Studies?}
\label{sec-challenges}

Despite a shared perspective on the importance of replication and common suggestions to strengthen empirical foundations across visualization, 
experts all agreed that very few replication studies have been published at visualization venues. 
However, their perspectives on the reasons behind the lack of replication studies were more diverse and, at times, in conflict. 
These reasons include established value systems, social considerations, and limitations arising from general incentive structures for researchers. 
For the purposes of discussion, we split experts' opinions 
based on two perspectives: why researchers do not 
replicate others' work
and why paper authors do not increase their own work's reproducibility and replicability.

\subsubsection{Reliance on Novelty and Reviewing-Publication Stress}

Several 
reasons for the lack of replication came from or were related to the academic culture of visualization. Like most research areas, visualization publishing favors and values novelty 
over validation.
Participants noted that this value set may create a potential situation where, as prior research has described, we keep adding new floors (e.g., tools and systems built on heuristics) to a building without carefully checking if the ground floor (e.g., the underlying theory and principles) is solid~\cite{kosara2016empire, correllAreWeMaking2022}. 

\vspace{0.1em}

\noindent \textbf{On Replicating Other's Work}:

Academic incentive structures that prioritize publishability were commonly cited as reasons participants 
conduct more replication studies. 
\begin{quote}
    ``\emph{VIS is very similar to many or all other communities that deal with science, we get things done from reviewers who prioritize novelty.}'' [$P20$].
\end{quote}
The current review criteria, which prioritize papers presenting novel techniques, algorithms, or applications, 
were perceived as failing to recognize the value of replication studies, which are focused on rigor, validation, and generalizability rather than groundbreaking new insights~\cite{correll2020we, isenberg2025panel, chen2025how}.
Therefore, replication studies were seen as unlikely to be published unless they ``\emph{add novelty}'' [$P20$].
IEEE VIS, ACM CHI, and other major visualization/HCI research venues are seen as a venue for ``\emph{publishing new results}'' instead of ``\emph{replicating things}'' [$P25$].

This novelty effect was not limited to review. Participants noted that, for many researchers, replicating past work may not be as interesting as 
solving newer, open problems: ``\emph{People don't always want to climb an old mountain if there are a lot new ones.}'' [$P14$].

Similarly, the often academically-centered culture of visualization research leads to additional pressures stemming from academic career needs: ``\emph{PhDs need to graduate and professors need to get promoted and tenured}'' [$P8$] and, maybe more importantly, ``\emph{get funded}'' [$P19$]. These needs 
require researchers to consistently produce novel 
research as well as publish papers, making it less 
attractive for students and early career researchers to conduct replication studies, which are perceived as harder to publish and less impactful overall.

Purely from a paper publication perspective, experts provided alternative suggestions as to how visualization may begin to address these barriers and encourage more replication studies. For example, participants suggested that people conducting replication studies may 
shift their approach and focus to highlight the study's value by:
    ``\emph{pulling something from another field and bringing it back with advanced knowledge visualization community}'' [$P22$], or ``\emph{replicat[ing] multiple studies that can fit in the same overarching theory}'' [$P14$].
Though replication has already been recognized as part of the broad intellectual diversity in visualization contributions~\cite{lee2019broadening}, 
prevailing sentiment within visualization research remains that ``\emph{there's still nowhere to actually publish replication studies in visualization research}'' [$P2$].

To overcome this challenge, many experts suggested the community could consider a separate ``\emph{replication track or workshop}'' [$P4, P9, P12-P15, P18, P19, P22, P23, P26$] 
that only 
publishes replication results.
Moreover, some experts have even more progressive perspectives: they think a pure replication paper should be published at top visualization venues if it is rigorously and meaningfully conducted:   
    ``\emph{we can reward people for doing things... from a truth-seeking perspective valuable}'' [$P21$], and 
    ``\emph{science is iterative, and nothing is completely novel, anyway}'' [$P16$].

\noindent \textbf{On Enhancing Our Own Replicability}:

\textbf{Fear}. 
Experts noted that authors may be afraid that 
making their work more replicable and reproducible may introduce additional anxiety into the review-publication process.
For example, preregistration outlines an intended plan for the research
\cite{besanccon2024merits}; however, not all reviewers have enough knowledge to consider preregistration correctly in review: ``\emph{it does happen sometimes that your preregistration is used against your paper}'' [$P16$].
Authors may be afraid that by enabling replication, reviewers and others ``\emph{could find mistakes in their work, rendering the publications invalid, such that they would lose their work}'' [$P23$].

\textbf{Lack of Rewards and Direct Benefits}.
Another major challenge for incentivizing reproducibility during publication is that visualization lacks a useful reward system for replicable and reproducible papers.
These papers are not treated as having a``\emph{plus sign added to their novelty or contributions}'' [$P26$] compared to others.
Given that authoring reproducible and open materials requires additional effort, 
authors may wonder ``\emph{what can we benefit from}'' [$P14$] 
the effort 
to make the work more replicable and reproducible,
    ``\emph{Is producing a `better' paper enough reason for doing one more month of coding? Maybe not for some}'' [$P3$].
Experts suggested more actionable rewards, including ``\emph{badges like other research communities}'' [$P15$] such as databases, systems, and security venues; ``\emph{replicability and reproducibility recognition award}'' [$P1$]; and ``\emph{add[ing] reproducibility as part of reviewing suggestions for applicable papers}'' [$P20$].

However, 
the strength of these incentives remains unclear, in part as they occur post-publication. 
While some reviews recognize steps taken, experts noted that a paper with improved 
replicability and reproducibility will not likely have an explicitly higher acceptance rate, because considering these factors ``\emph{does not fit with the current community norm}'' [$P20$].
Unlike the applied security community~\cite{olszewski2025reproducibility}, there is no norm of artifact evaluation in visualization research, so such awards may result in a situation where these incentives are insufficient for the additional work: ``\emph{A badge means nothing when you try to promote tenure or to graduate.}'' [$P8$].

\subsubsection{Lack of Training}

Similar to the challenges arising from a lack of statistical and methodological training, experts noted that lack of formal training may mean that people are unfamiliar/uncomfortable with effective replication studies and producing the necessary materials for replicability.

\vspace{0.1em}

\noindent \textbf{On Replicating Other's Work}:

Without adequate pedagogical emphasis on 
methods of replication, researchers might feel overwhelmed in designing and conducting such studies effectively, even if they understand its importance~\cite{buzbas2023tension}.
\begin{quotation}
    ``\emph{One thing I'd love to see is making replication studies approachable for early-career students...Maybe by creating a target list of recent replicable papers and introducing these projects into classes.}'' [$P14$]
\end{quotation}
Vis Repligogy~\cite{syeda2024vis} provides an example for how this might be achieved. It provides a 
framework that includes replication methods for integration into visualization curricula such that students are exposed to concepts in replication as part of their early training in the space.

\vspace{0.1em}

\noindent \textbf{On Enhancing Our Own Replicability}:

\textbf{More Effort vs. Limited Energy}.
Research data and infrastructure are often messy in their raw forms. 
Given the 
the current lack of formal training in replication, 
student authors often face the need to train themselves in how to structure materials for reproducibility concurrently with creating these materials and authoring papers. 
However, we only have ``\emph{limited energy}'' [$P25$] in doing research and are often driving towards firm deadlines.
As reproducibility is not typically taught as part of the visualization research and design process, making research reproducible may introduce substantial overhead during paper submission, which is frequently subject to firm deadlines. 
For example, in systems work, students usually ``\emph{prioritize efficiency but not quality when constructing a tool}'' [$P2$]. 
Researchers may not be confident in the quality of their code, making them ``\emph{afraid to show `dirty' code, programs are `not optimized', bugs, and overall not proud to have others see the code}'' [$P23$].
It may take ``\emph{days to months}'' [$P3$] to prepare the code for public release. 
For empirical work, if someone is using preregistration, they ``\emph{need to know how to use the platform, what it means, and be able to counter reviewers' points}'' [$P17$], \fix{because it is possible that something noted in preregistration (which may be later revised to strengthen the research design) will be used as a critique in reviews~\cite{besanccon2024merits}}.

\subsubsection{Irreplicable Visualization Research Has No Real Risk}

Beyond the training issues, researchers may inherently view replication as less critical as the consequences of incorrect or irreplicable work are seen as less substantial in visualization than in disciplines like medicine.
Experts mentioned that irreplicable or irreproducible results in visualization research are less likely to pose a real risk to human life.
While this perspective may discourage researchers from conducting replication studies, it also diminishes the community's focus on empirical foundations.
\begin{quote}
    ``\emph{In other fields, if a finding is not replicable, it may mean that it will impact society in a way that's bad, like in the public health field. So people try to replicate your findings---it's everything has to be replicated by default. That's not the case for VIS research. What is the worst outcome possible? Your software is not useful. No one cares. For the public, it will never matter.}'' [$P16$]
\end{quote}
 
Unreliable results in 
fields such as healthcare or medicine can lead to severe consequences, such as millions of dollars spent on ineffective 
treatments or serious adverse drug reactions. 
However, in visualization, the stakes are much lower: ``\emph{three pixel differences in a visual design guidelines will not hurt any person.}'' [$P6$].

\subsubsection{Potential Failures May Reduce the Community's Credibility}

Reports suggest that more than 60\% of famous psychological studies cannot be successfully replicated~\cite{open2015estimating}, but we do not yet
know 
what the case will be for visualization research. Participants feared that a high replication failure may damage the credibility of visualization research broadly.  
    ``\emph{We may be a little bit scared if we see that two-thirds of VIS research papers didn’t work in replications.}'' [$P6$].
People are afraid of being a community that conducts studies on ``\emph{unfaithful research area}'' [$P6$], \fix{potentially leading to bias against the credibility of visualization research}.

\subsection{Conflicts in Suggested Practices}
\label{sec-4.3}

Experts proposed recommended practices that can improve reproducibility, replicability, and the overall empirical rigor.
However, 
there are opposing opinions among experts 
as to the importance and execution of these practices. 

For example, in recent years, the visualization and graphics communities have introduced a Graphics Replicability Stamp Initiative (GRSI) to give a badge recognizing certified replicable papers~\cite{isenberg2024state}.
Many experts praised this as a good step forward.
However, 
others noted that it simply recognizes that papers follow best practices for replication, ``\emph{it does not `replicate' the experiments}'' and ``\emph{is highly misleading for researchers from another field who would interpret it wrongly as `the study has been replicated'}'' [$P13$]. Further, 
independent volunteers award the recognition without established conventions for ensuring replicability. 
In contrast, as $P1$, $P15$, and $P26$ noted, database, systems, and security communities' artifact reproducibility badges were usually given by an individual artifact evaluation committee, in which a selected set of members manually conducted the reproduction/replication of the given code for each paper~\cite{olszewski2025reproducibility}.

The opinions are similar for preregistration.
Many experts suggested following preregistration practices in empirical work to improve replicability and reproducibility.
However, preregistration can be ``\emph{less helpful}'' [$P16$] and even ``\emph{risky}'' [$P17$] until most community members have ``\emph{enough correct understanding}'' [$P16$] of it to correctly evaluate preregistration as part of the research process.

\subsection{Moving Beyond Replicability and Reproducibility}
\label{sec-4.4}

While we conventionally characterize replicable and reproducible research as following a unified set of best practices, some experts noted that these ideas should be adapted to be sensitive to the specific areas of research. Examples where traditional practices may fail include:

\begin{itemize}
    \item \textbf{Design study} and \textbf{qualitative} researchers may find it impractical to document every tacit decision made over years of collaboration. \rev{Further, the development of these tools is often deeply grounded in the unique needs and experiences of individual domain experts.}
    ``\emph{It's impossible to make a design study conducted for three years with domain experts replicable.}'' [$P17$]
    
    \item \textbf{Industrial} researchers face challenges because of ``\emph{NDAs and other restrictions on the company}'' [$P24$] or ``\emph{for patent application}'' [$P5$].
    
    \item Replicating or reproducing a work on \textbf{accessible data visualization} is also challenging as ``\emph{the population is unique and diverse with a need of customization}'' [$P10$] due to factors such as comorbidities of different conditions.
    
    \item \textbf{Scientific visualization} research often ``\emph{deals with terabytes of sensitive data [that researchers] usually do not have the rights to release}'' [$P22$].
    
    \item \textbf{Mixed reality}, \textbf{situated}, and \textbf{immersive analytics} research needs ``\emph{specific equipment, platforms, and [system and real-world] environments}'' [$P25$] that can create conditions affecting the replicability of particular results.

    \item Large language models' outputs and conversations can be ``\emph{inherently not replicable}'' [$P24$], providing challenges for \textbf{VISxGenAI} and \textbf{GenAIxVIS} research. 
\end{itemize}

Some participants even called for the addition or rebranding of these ideas to focus more on how reproducibility can better align with the core intent of the corresponding contributions, such as transferability and generalizability~\cite{drisko2025transferability}.
The terms reproducibility and replicability have been widely communicated and connected, sometimes incorrectly, with ``\emph{exclusive meanings}''  [$P20$] by the public, which have already impacted researchers.
\begin{quotation}
``\emph{Replicability and reproducibility were somehow connected to high research quality. But a reproducible and replicable paper does not mean it is conducted rigorously and really with good research quality.}'' [$P6$]
\end{quotation}
Instead, for visualization research, the need to promote empirical foundations may mean moving beyond the range of only these two terms to consider the spirit of the needs these ideas are intended to fill.
\begin{quotation}
    ``\emph{VIS is a diverse community open to methods coming differently. The value of a contribution doesn't rely on replicability and reproducibility. Rigorous work can be conducted and trusted even when replication is impossible. We are not under the same value systems that prioritize them.}'' [$P20$]
\end{quotation}
That is, even if a specific study
is difficult to replicate, the lessons learned about effective visual encoding or interaction techniques might be highly transferable to future research.
``\emph{Clear and detailed reporting of the methodology, context, and findings}'' [$P17$] can enable other researchers to understand the core principles and potentially adapt or apply them in different settings.
The use of complementary terms like transferability and generalizability could 
be more inclusive of contributions and areas of study within visualization that do not directly connect to 
reproducibility as conventionally framed and engage a broader audience inclusive of practitioners, for whom classically empirical ideas like reproducibility may hold limited value.

\subsection{Why Do We Still Need Replication Studies?}
\label{sec-4.5}

Given the challenges associated with conducting replication in visualization, 
one might naturally question whether the need for replication outweighs the potential challenges. 
However, 
experts widely acknowledged the benefits that replication studies can bring to visualization research.
These studies are seen as crucial for validating original findings, ensuring that they are robust and not ``\emph{due to chance or methodological flaws}'' [$P14$].
Six experts discussed the same example: Harrison et al.~\cite{harrison2014ranking} replicated Rensink's initial study~\cite{rensink2010perception} on the perception 
of correlation in scatterplots, and Kay and Heer~\cite{kay2015beyond} further reanalyzed Harrison et al.'s results with Bayesian models. This sequence of studies has led to 
further replication to inform a range of related design knowledge~\cite{yang2018correlation, mccoleman2021rethinking}, 
including demonstrating how research might use neural networks to assist visual perception research~\cite{yang2023can}.

Such %
growth of knowledge through replication raises the idea of \textbf{replication distance}~\cite{buzbas2024statistics}:
instead of viewing reproducibility as an inherent property of science, the concept of distance measures the difference between an original study and its replications. As replications grow in distance, they may simultaneously lend support to the theories derived in the original study and steadily add new knowledge grounded in a successful replication. 
Under this concept, these correlation 
studies can be regarded as a sort of ``\emph{cross-validation}'' [$P11$] at different distance of the others. In the Harrison et al. example, each subsequent replication added/adjusted slightly more to our understanding of correlation perception.
When we are able to 
cover an important distance space, we 
generate a more holistic understanding of a research topic.

Furthermore, replication studies can help to build ``\emph{generalizable knowledge (by testing visualizations) in different environments}'' [$P2$, $P3$, $P15$, $P28$], such as varying datasets, settings, and user groups.
A commonly discussed example is that Heer \& Bostock~\cite{heer2010crowdsourcing} demonstrated the opportunities enabled by crowdsourcing platforms to conduct graphical perception studies by replicating classical studies from Cleveland \& McGill~\cite{cleveland1986experiment} on Mechanical Turk.
Recently, those studies have been extended to young children~\cite{panavas2022juvenile} and blind or low-vision people~\cite{khalaila2025they}.
These works can broaden knowledge across the entire visualization field. For example, most empirical graphical perception studies are now conducted on online platforms motivated by the successful replication efforts of Heer \& Bostock.

Replication can also help identify the ``\emph{boundary conditions}'' [$P22$, $P23$] under which a particular visualization approach is effective.
$P16$ noted the example that Dragicevic \& Jansen~\cite{dragicevic2017blinded} failed to replicate a previous claim~\cite{tal2016blinded} that charts with text can better promote persuasion than text only.
\fix{The original study~\cite{tal2016blinded} found that visualizations can improve the persuasiveness of drug efficacy because charts are associated with science, while Dragicevic \& Jansen's replication raised the possibility that the effects in the original study  could 
simply stem from charts improving data understanding~\cite{dragicevic2017blinded}.}
Their work helped identify a potential boundary condition to ``\emph{avoid over-interpretation}'' [$P16$] of visualization effects.

Further, replication helps ``\emph{ground principles}'' [$P8$, $P9$] or ``\emph{provide theory}'' [$P4$, $P12$, $P14$] for visualization guidelines and heuristics by connecting different research topics and even insights from interdisciplinary communities.
One representative example is that cognitive psychology principles on visual capacity limits~\cite{haroz2012capacity} and studies on multiclass visualization perception~\cite{gleicher2013perception}
were connected 
to form a theory-based and empirically-grounded understanding of categorical visualization effectiveness~\cite{wang2025characterizing} via a series of replications on categorical perception~\cite{tseng2024shape, tseng2023evaluating, tseng2024revisiting, tseng2026redundant}.
Each time researchers conduct a new study partly replicating past work, they can simultaneously confirm past knowledge and generate novel ideas to create more rigorous bridges between theory and practice.

$P4$ raised an interesting perspective on replication for theory papers. They suggested that when
a framework or pipeline ``\emph{got successfully employed by a later work}'', we can look at it as a conceptual replication~\cite{derksen2022kinds}, a case where one tests the core theory underlying a prior study using a different approach.  
For example, 
Tukey's idea of diagnosing scatterplots~\cite{tukey1985computer} was concretized as Wilkinson's Scagnostics~\cite{wilkinson2005graph}; Wilkinson's Grammar of Graphics~\cite{wilkinson2011grammar} is embodied in %
tools like D3~\cite{bostock2011d3}.
However, as it is still not common to talk about replicability for theory papers, 
the operationalization and subsequent benefits of replicability for theory require future study.

%% file: Sections/05-sec-discussion.tex
The long-term stability and success of research rest not only on the speed at which we develop new tools and techniques, but on the structural integrity of its cornerstones---rigorous empirical foundations.
While researchers acknowledge the importance of replication, the 
key insights that emerged from our interviews extend well beyond replicability and reproducibility alone, touching on deeper structural questions about the field's scientific culture.
\rev{Reflecting the patterns we observed in interviews, experts agreed that replicability and reproducibility matter, yet disagreed about their role in rigor and the field's empirical condition, the usefulness of particular practices, and which contributions can be replicated.
The generally optimistic experts emphasized the growth of empirical methods, while more cautious experts pointed to selection effects, limited training, novelty-oriented review, and the absence of rewards.}
This section further explores how we might strengthen the empirical foundations through more open discourse on what constitutes rigor (\autoref{sec:discussion_rigor}), cultural shifts away from insularity (\autoref{sec:discussion_echoChamber}), and greater epistemological diversity and pedagogical reform (\autoref{sec:discussion_pluralism}).

\subsection{What Do We Mean by Rigorous Research?}
\label{sec:discussion_rigor}

There have long been discussions in 
visualization about conducting more rigorous research~\cite{kosara2016empire}. 
However, in a field as inherently multidisciplinary as visualization---sitting at the intersection of computer science, cognitive psychology, signal processing, and design---what counts as \emph{rigorous} is not always self-evident \rev{and does not follow a single pathway}~\cite{bak2024claims}.

Initial work from Meyer \& Dykes proposed potential criteria for rigor in design studies drawn from design epistemologies~\cite{meyer2019criteria}, but the broader visualization community still lacks \rev{``\emph{widely-accepted criteria, guidelines, or metrics}'' [$P23$]} for rigor. Given that rigor is a core component of the values of any research contribution, visualization research must address two questions: what rigor consists of and where it can be demonstrated~\cite{van2024makes}.

Synthesizing what we observed from experts, we found that the research community frequently conflates rigor with \textit{specific methodological rituals}---user studies, statistical significance, evaluation counts---rather than with the underlying inferential integrity these rituals are meant to serve.  
\rev{The form and centrality of these rituals to rigorous research was a significant factor in divergent opinions on the foundations of the field. Critically, while replicability can impart rigor, the underlying methods must be sound and appropriate to the contribution. Different subfields in visualization will need different criteria to assess research rigor.}
\rev{However, it is universally important} to distinguish between the \textit{performance} of rigor and the \textit{substance} of rigor.

\subsubsection{Avoiding the Performance of Rigor}
\label{sec:perf-r}

\rev{As mentioned by most experts}, in many contemporary visualization and HCI venues, rigor has increasingly become conceptualized through performative acts \rev{such as following generic steps for reproducibility from positivist perspectives}---a set of ritualized behaviors intended to satisfy a reviewer's checklist rather than to genuinely verify a scientific claim~\cite{lin2024striking, correll2020we}.
This \emph{performance} is often a defensive reaction to the reviewing-publication pressure, where the absence of a specific ritual (e.g., a user study) can become grounds for rejection regardless of the paper's actual contribution~\cite{isenberg2025panel}.

These performances take different forms across contribution types. In systems and technique papers, a common pattern is the \emph{tacked-on} evaluation \cite{greenberg2008usability}: 
a small-scale, usually underpowered evaluation appended to a systems paper to \rev{``\emph{prove it ``works''}'' [$P14$]}, relying on 
comparison measures that are too coarse to provide meaningful information (e.g., \rev{``\emph{only assessing preference ratings}'' [$P21$]}) or skewed tasks (e.g., competing with tools designed for \rev{``\emph{entirely different tasks}'' [$P1$]}),
even when the system's primary contribution is its technical novelty or architectural design. 
In \rev{quantitative study}, 
we see evidence of overreliance on $p$-values and \rev{``\emph{$p$-hacking}'' [$P16$]}:
reporting $p<.05$ without discussing effect sizes or practical significance, using \rev{``\emph{arbitrary thresholds}'' [$P27$]} in statistics as a cloak of rigor rather than as evidence for a substantive claim~\cite{gigerenzer2018statistical}.

We call on reviewers and researchers to look past these surface markers and prioritize the scientific process.
Rather than producing papers that \rev{``\emph{look like science}'' [$P23$]} from a distance, the community could develop frameworks to ensure the structural integrity behind evaluations and use theory to practice hypothesis-driven research design and evaluation. 
Review processes must likewise adapt to respect appropriate methods for imparting rigor. For example, the community should deter reviewers from rejecting papers for simply not having a user study~\cite{greenberg2008usability}.
Reviewers and authors should reach the same level of understanding to avoid the performance of rigor.

\subsubsection{Prioritizing the Substance of Rigor}

In contrast, the \textit{substance} of rigor is an internal quality of the research process, rooted in intellectual contribution with a \rev{``\emph{logical chain}'' [$P4, P26$]} of inference~\cite{devezer2021case, bak2024claims}.
At its core, rigor is the degree to which a researcher's claims are supported by their evidence and the transparency of the process used to bridge the two. It is not a binary pass/fail of a hypothesis based on a single $p$-value, nor is it about doing every kind of possible evaluation. Rather, the substance of rigor manifests in the strength of the logical connections between the data, research methods, visualization design, and the user's insight. \rev{In quantitative empirical research, experts noted that replication and reproducibility can impart such rigor, but raised concerns about the validity of these constructs if the original study itself is flawed.}
Substance is what allows a peer to trust that the findings are sound and generalizable, not simply an artifact of the experimental design. 
\rev{For a system, technique, or application, it can require well-justified tasks and motivation, adequate visual designs rooted in literature, and appropriate evaluations that connect to motivation with killer examples to ``\emph{evaluate by reviewers' eyes}'' [$P21$].
For a qualitative or design study, it can instead require reflexive accounting of the researcher's position, a transparent path from observations to designs and claims, and sufficiently thick description for ``\emph{persuasive}'' [$P17$] evidence and knowledge to support its transferability.
Overall, there's no checklist of rigor for the whole community; instead, different types of research will require different ways of making evidence and interpretation accountable to the claim.}

We posit communicating rigor by building a coherent \textbf{faithful narrative arc} within research: an argument where every decision is a justified link in a chain of inference. This means (i) justifying why specific designs or techniques were chosen over viable alternatives, (ii) grounding those justifications in established theory, previous empirical findings, documented domain constraints, or pilot studies, and (iii) ensuring the evaluation or study evidence actually reflects the claim being made.

\subsubsection{Towards Radical Honesty in Paper Writing}

As noted in \autoref{sec-challenges}, 
the added labor of substantive rigor and potential misalignment of expectations during review make motivating researchers to prioritize the substance of rigor challenging. 
The reasons for adding tack-on studies could be that researchers feel certain that reviewers will 
reject any paper lacking a user study, even if the study is somewhat ``\emph{silly}'' [$P21$]. 
Experts noted reviewers may also prefer a fluent research arc without discussion of failure to avoid rejection from the failures appearing to clutter the end contribution, seeming obvious in hindsight, or making the paper less clear.

We call for embracing \textbf{radical honesty} in paper writing and reading as a way to ensure a faithful narrative arc.
This idea refers to stripping away academic pretense, ego, and the pressure to propose only \rev{``\emph{perfect findings}'' [$P2$]}, focusing instead on faithful truth and transparency in research~\cite{williams2023radical}.
It encourages exposing raw and sometimes messy thoughts, acknowledging limitations, and sharing the genuine and sometimes uncomfortable process behind the results.
In research papers, remaining faithful to the research process means embracing its iterative nature. 
Research is rarely linear---we can experience false starts, failed designs, misunderstandings with collaborators, and other challenges---yet it is usually presented as a flawless progression from idea to success.

Science is advanced through both success and failure.
However, we rarely see reports of failures, iterations, and backstories behind successful research.
Visualization research should value initial work transparent in its backstories~\cite{yang2024backstory, yang2023swaying} as well as presenting detailed research steps and challenges in formats like \rev{transparently reported design studies~\cite{Akbaba2023Troubling, kauer2024discursive, he2025using}} and co-design workshops~\cite{kerzner2018framework, elshehaly2022creative, wu2024our}.

\rev{As noted by several experts ($P10, P11, P17, P22$), Yang et al.'s design chronicle of election-forecast visualizations~\cite{yang2024backstory} illustrates what radical honesty can look like: the paper preserves the sequence of design decisions, the goals and constraints that shaped them, the feedback that exposed problems, and the reasoning behind subsequent changes.
This inspired an actionable approach to ensure radical honesty by (1) maintaining a dated decision log linking design changes to observations or stakeholder feedback, (2) reporting discarded alternatives, failed pilots, and deviations from original or preregistered plans, (3) separating exploratory observations from confirmatory claims, and (4) sharing versioned documents or qualitative notes, stimuli, analysis materials, or an access-controlled description when data cannot be released.
Authors can also state which parts of the backstory are situated and non-transferable, rather than presenting a retrospective design rationale.
Radical honesty therefore does not mean disclosing confidential data or every private thought; it means giving readers enough provenance to understand how the contribution became what it is and where its evidence may fail.}

However, many current incentive structures 
work against the idea of radical honesty, like reviewing-publication pressures \rev{discussed in \autoref{sec-challenges}}.
Instead, we encourage the community
to recognize the value of radical honesty in reporting challenges, breakpoints, and failures in research during both writing and review.
We encourage authors to imbue substantive rigor into their work by writing with authenticity, removing the professional mask and without self-censorship that hide the true 
intellectual and practical processes leading to a successful contribution to create more compelling, authentic, and ultimately trustworthy, visualization research.

\subsection{Replication Crises vs. \rev{Replication as a Practice}}
\label{sec:discussion_echoChamber}

The term \textit{replication crisis} has become common---perhaps too common---in the sciences. There is a danger that the discourse around it has become an \textit{academic echo-chamber}: a conversation that mainly circulates among a narrow group of researchers with similar viewpoints and \rev{therefore cannot represent the visualization community's full intellectual and professional diversity}.
Experts said, based on past experiences in RepliCHI and other related efforts, ``\emph{every year the same 10/20-ish people}'' [$P7$] join major discussions, and they may have ``\emph{... failed to really communicate (the idea of replicability) to the whole community}'' [$P11$].
Our own observations echo this: 
\rev{many experts provided very insightful opinions during our interview, often challenging opinions about replication, as reported in \autoref{sec-4.3} and \autoref{sec-4.4}. However, most of them did not engage in past discussions within the field, so these opinions were usually not reflected in published guidance.}

If we allow too much of the traditional \emph{sinking ship} narrative of the replication crisis to drive our concept of rigor and underlying methods, we risk alienating \rev{a substantial subset of visualization and HCI research that may not fit into the positivist framing, such as qualitative, design study, and industrial researchers}.
When ``\emph{the empire}'' (draws on Kosara's characterization \cite{kosara2016empire}) values only a specific type of empirical quantitative verification, it denies these practitioners a seat at the table and dismisses vital contributions simply because they cannot be re-run in a lab setting.
It also means that those currently at the center of these discussions miss a wealth of challenges and potential solutions that could more deeply and meaningfully characterize rigor for visualization research as a whole.

Further, we note that targeting a 100\% replication rate is neither realistic nor desirable.
Doing science, especially on a novel topic, inherently carries high risk.
As scientific discovery operates at the edge of the unknown, high uncertainty and a lack of robust frameworks naturally make early findings possibly unstable, especially in areas like visualization and HCI where we do not have an agreed-upon universal body of theory or axioms describing all human interactions. 
It remains possible, sometimes even common, that a preliminary finding in a novel topic can be impacted by confounding factors that people were unaware of at that time.
We wish to draw a distinction between replication as a \textit{practice} and the replication crisis as a \textit{narrative}. Replication itself remains valuable---it validates findings, identifies boundary conditions, and builds generalizable knowledge. But the crisis framing converts a useful practice into a litmus test for scientific legitimacy, risking moral authority over researchers whose work operates under different constraints or methods, and \rev{overstating replication as a golden criterion rather than a useful practice}.
To ensure rigorous science, advance science, and build knowledge, our core message is this: \textbf{the replication crisis may not be helpful, but increasing awareness of and actions toward replication \rev{as a practice} are}.

\subsection{Epistemological Pluralism and Rigorous Research Pedagogy}
\label{sec:discussion_pluralism}

Human-centered research topics like visualization and HCI are inherently pluralistic---they draw from diverse methodologies, research questions, and application domains~\cite{akbaba2024entanglements}.
\rev{As identified in our interviews,} we are a community of many ``\emph{truths}'' and ``\emph{foundations}'' [$P11$].
A computer scientist might see truth in algorithmic complexity; a psychologist sees it in human performance metrics; a designer sees it in the successful adoption of a tool by a domain expert.
No single epistemology can adjudicate among these perspectives, and attempting to enforce one risks marginalizing contributions that operate under different but equally legitimate standards of evidence.

This pluralism complicates any top-down solution. Terms like \textit{transferability} and \textit{generalizability} have been proposed as complementary standards for replication in subdomains where traditional replication is impractical. Like several of our participants, we argue that these proposals point in the right direction. At the same time, they are notoriously difficult to operationalize compared to replication and reproducibility. Developing a separate checklist of validity criteria for each subdomain would also reproduce the very problem identified in \autoref{sec:discussion_rigor}: substituting ritual compliance for inferential reasoning, just with more or different rituals. If the visualization community cannot prescribe what rigor looks like for every epistemological orientation through top-down guidelines, 
guidance must come from the bottom up: from training researchers to reason about what rigor means for their own work.

\rev{Such pluralism means a consensus definition of rigor may not be possible nor desirable.
Our findings suggest the common commitment should be to make the evidence for a claimed contribution inspectable and proportionate to its stakes, while the methods for constructing and validating this evidence can differ by contribution.
A perception experiment might prioritize replication, power, and statistical sensitivity; a design study might prioritize contextual documentation, reflexivity, and transferability; a system paper might prioritize accessible artifacts, stress tests, and boundary conditions.
A shared commitment or reporting vocabulary can make these differences legible without forcing every contribution into the same method.}

\rev{Concerns about existing training and pedagogy raised in our interviews suggest that achieving this commitment must start through education and training.} Current visualization research training relies heavily on learning by examples: students read published papers and mimic their methods. 
The lack of a faithful research arc can make this approach problematic: 
it is rare that experienced researchers share how they are conducting research in detail.
However, surfacing the full backstory behind a research project, as exemplified in Yang et al. \cite{yang2024backstory, yang2023swaying}, can help students better understand the messiness of the research process, including trade-offs in rigor and meaningfully embracing and responding to failures.
For example, $P17$ said ``\emph{My students are very excited [by the backstory paper \cite{yang2024backstory}]. They learned a lot in how to design studies and do visualization research. I hope there are going to be more [papers like this]}''.
However, Yang et al. was the only paper that experts could recall that uncovered the inner journey of a visualization research project, providing limited learning resources.

This lack of guiding examples leaves junior students poorly equipped to conduct rigorous research.
We 
instead propose teaching rigor as a core epistemic practice within visualization. 
The goal in this teaching should not be to normalize replication as routine chore work 
nor to incentivize students to reproduce classical studies ad infinitum~\cite{syeda2024vis}, but to position replication, reproducibility, and other substantive components of rigorous research practice as a diagnostic methodology for critically thinking about claims, assumptions, and boundary conditions in existing work and for developing work that allows future research to perpetuate.

Replication can then be motivated by epistemic tension.
It requires training students to read papers not as documented truth but critically as arguments shaped by methodological constraints.
It requires bridging theory and methodology in thoughtful ways that encourage rigor, transferability, and/or generalizability, thus applying that training as an actionable lens for evaluating existing work.
In this way, students would engage deeply with primary literature and learn to identify moments where results seem underdetermined, overgeneralized, or insufficiently powered depending on different types of research and corresponding forms of rigor.
Replication with purpose then becomes one strategy among several for strengthening the chain of inference, motivated by the researcher's own judgment to further ground rigorous empirical research rather than encouraging replication for replication's sake.

\subsection{Limitations}
\label{sec:discussion_limitations}

\rev{Although our recruitment sought diversity in research background and perspective, participation was voluntary and may overrepresent researchers who were especially engaged with these topics.
While not all of our participants were traditional positivist empiricists, future work should engage in a deeper exploration with a larger set of experts to better characterize qualitative, design-oriented, or situated rigor.}
\rev{Further, interviews captured participants' retrospective opinions, not direct observations of research or peer-review practice.
Future work should consider means for acquiring a more objective account, such as ethnography or surveys of submitted papers, to better assess expert-mentioned challenges with quantitative evidence from peer-review data.}
\rev{While our current results are largely theoretical, we aim to work on more actionable guidelines sensitive to the diverse nature of visualization research to help authors more easily achieve radical honesty and to engage practices such as replication, reproducibility, and complementary methods to effectively perform rigorous research.}

%% file: Sections/06-sec-conclusion.tex
Visualization stands at a crossroads where pressures for rapid innovation sometimes conflict with the need for 
strong empirical practice.
We conducted a series of interviews with visualization experts to understand these tensions in practice, finding 
that while replication matters, the quality and execution of these ideas are critical and must be sensitive to the goals and methods of the research at hand.
Replicability must be viewed as a practice of community service and intellectual honesty rather than a prescriptive panacea for rigorous research.
We should focus on the actionability of replication rather than the catastrophization of the replication crisis and embrace an epistemological pluralism that recognizes the diverse nature of replication in visualization.
We believe the longevity of visualization research is better served by a pedagogical shift from rote methods to teaching rigor as epistemic practice.
Ultimately, we hope these can help ensure that the cornerstones of our empirical foundations are enduringly solid.

%% file: Sections/Appendix.tex
\section{Materials and Preliminary Literature Review}
\label{appd-lit-review}

We derived our interview questions from a preliminary, non-exhaustive review of visualization papers related to replication.
Note that these efforts do not aim to exhaustively explore the literature, but give experts a hook to help inspire their opinions.
To conduct this review, we first collected two 
reports from IEEE VIS 2024, namely the \emph{State of Open Practices Report}~\cite{VIS24Open} and \emph{On Replication Studies}~\cite{VIS24Replication}.
We 
then assembled a corpus of papers that contained ``replicat*''/``reproduct*'' in their title and/or abstract from a collection of papers published before 2025 from IEEE VIS, EuroVis, and visualization papers at ACM CHI via \texttt{vispubs}~\cite{2024_preprint_vispubs}.
We manually filtered this 
corpus to select the papers that ``replicate'' a prior work, either from visualization research or other disciplines.
We found 12 papers and categorized the contributions of their replication part into five types of insights based on the study outcomes: 1) validation of findings (e.g., Kay et al. ~\cite{kay2015beyond}); 2) cannot replicate previous results (e.g., Dragicevic and Jensen \cite{dragicevic2017blinded}); 3) advanced knowledge (insights beyond existing results on the same visualizations, e.g., Kay et al. \cite{kay2015beyond}); 4) new empirical knowledge (new insights on the same study with different visualizations, interactions, or user cohorts, e.g., Panavas et al. \cite{panavas2022juvenile}); and 5) evaluating new techniques/tools (e.g., Okoe and Jianu \cite{okoe2015graphunit}).
We presented the %
organized corpus to experts during the interview as a form of design probe to help ground our conversations. Please see the supplemental files for those materials.

The materials obtained from our preliminary literature search were provided in different stages of the interview: the non-exhaustive survey was provided during \textbf{C3} to help provide shared examples and context, and the IEEE VIS Open Practices report was provided after \textbf{C4} to help recall the recent status from the community. 

\section{List of Concerns}
\label{appd-concerns}

\begin{itemize}
    \item \textbf{C1}: What is your current perception of the meaning of replicability and reproducibility?\vspace{-3pt}

    \item \textbf{C2}: How would you characterize the current empirical foundations within visualization research?
    \vspace{-3pt}

    \item \textbf{C3}: What is the meaning of replication studies in visualization research?
    \vspace{-3pt}

    \item \textbf{C4}: What challenges do you think prevent researchers from conducting replication studies in visualization research?
    \vspace{-3pt}

    \item \textbf{C5}: What are the challenges and barriers to improving replicability and reproducibility for visualization research?\vspace{-3pt}
    
    \item \textbf{C6}: What can we do to improve empirical foundations in the field?
    
\end{itemize}